\documentclass[10pt,aps,prl,twocolumn,superscriptaddress,floatfix,longbibliography]{revtex4-1}

\usepackage{graphicx}
\usepackage{amsfonts}
\usepackage{amssymb}
\usepackage{amsmath}
\usepackage{txfonts}
\usepackage{lipsum}
\usepackage[dvipsnames]{xcolor}
\usepackage{wasysym}
\usepackage[colorlinks=true, allcolors=blue]{hyperref}
\usepackage{bbold}
\usepackage{etoolbox} 
\usepackage[normalem]{ulem}
\usepackage{mathtools} 
\usepackage{multirow} 
\usepackage{hhline}
\usepackage{mathrsfs} 
\usepackage{soul}
\usepackage{array}

\usepackage[inline]{enumitem}

\usepackage{letltxmacro}
\LetLtxMacro{\oldsqrt}{\sqrt}
\renewcommand{\sqrt}[2][\mkern8mu]{\mkern-6mu\mathop{}\oldsqrt[#1]{#2}}

\begin{document}

\title{From symmetry-preserving spin fluctuations to altermagnetism-breaking magnetic order}

\author{Evgeny A. Stepanov}
\affiliation{CPHT, CNRS, {\'E}cole polytechnique, Institut Polytechnique de Paris, 91120 Palaiseau, France}
\affiliation{Coll{\`e}ge de France, Universit{\'e} PSL, 11 place Marcelin Berthelot, 75005 Paris, France}

\begin{abstract}
Altermagnetism is a collinear magnetic state characterized by momentum-dependent spin splitting in the electronic spectral function, protected by a specific spin-group symmetry.
Since Coulomb interactions preserve this symmetry, electronic correlations are generally expected to renormalize altermagnetic states rather than destroy them. 
Here, we demonstrate that nonlocal correlations can nevertheless destabilize altermagnetic order. 
In the minimal two-orbital Hubbard model proposed to realize interaction-driven altermagnetism, we find strong incommensurate magnetic fluctuations with orbital-dependent wave vectors along orthogonal crystallographic directions. 
These fluctuations strongly reshape the spectral function while preserving altermagnetic symmetry in the paramagnetic phase.
Upon cooling, the fluctuations drive a spin-density-wave instability, accompanied by a reversal of the local interorbital spin correlations from weakly antiferromagnetic to strongly ferromagnetic. 
The resulting parallel spin alignment between the orbitals is incompatible with the interorbital spin compensation underlying altermagnetism.
Remarkably, this mechanism is realized even in the absence of Hund's exchange, which conventionally favors parallel spins between orbitals, demonstrating that nonlocal correlations alone can favor competing magnetic order destabilizing altermagnetism.
\end{abstract}

\maketitle
Altermagnetism is a distinct class of collinear magnetic order characterized by momentum-dependent spin splitting of the electronic bands despite vanishing net magnetization~\cite{PhysRevX.12.031042, PhysRevX.12.040501, jungwirth2026symmetry}.
The combination of antiferromagnetic compensation and ferromagnet-like spin splitting has stimulated considerable interest in altermagnets as potential platforms for spintronics. 
Following the initial theoretical predictions, altermagnetic band splitting was observed by angle-resolved photoemission spectroscopy in MnTe and CrSb~\cite{krempasky2024altermagnetic, reimers2024direct, yang2025three}, while nanoscale imaging demonstrated the formation and control of altermagnetic domains in MnTe~\cite{amin2024nanoscale}. 
More recently, KV$_2$Se$_2$O was identified as a metallic room-temperature $d$-wave altermagnet, with a highly anisotropic spin-polarized Fermi surface (FS) and spin-density-wave (SDW) order emerging within the altermagnetic phase~\cite{jiang2025metallic}. 
A spontaneous anomalous Hall response has also been reported in Mn$_5$Si$_3$, a candidate $d$-wave altermagnet~\cite{reichlova2024observation}. These developments have established altermagnetism as an important direction in contemporary condensed matter physics and raised fundamental questions about the mechanisms governing its formation and stability.

Electronic correlations have received less attention than the band structure and symmetry properties of altermagnets. 
Most correlated electron studies have focused either on generating altermagnetic order or on how interactions renormalize its electronic spectrum.
Proposed mechanisms span orbital ordering~\cite{PhysRevLett.132.236701}, cold-atom Fermi-Hubbard settings~\cite{PhysRevLett.132.263402}, correlation-induced secondary order~\cite{PhysRevLett.133.086503}, symmetry-based minimal models~\cite{PhysRevB.110.144412}, itinerant magnetism in a multiorbital Hubbard model~\cite{PhysRevB.111.L020401}, coincident van Hove singularities in $\kappa$-Cl~\cite{yu2025altermagnetism}, Lieb-lattice Hubbard models~\cite{2g3v-z76q, s31h-hk2v}, systems without crystalline symmetry~\cite{zqnk-153f}, and extended-Hubbard interactions~\cite{k5vw-c9ks}. 
In the Shastry–Sutherland Hubbard model, interactions generate altermagnetism with spin-split excitations persisting into the Mott regime~\cite{PhysRevB.110.205140}. 
Additionally, correlations have model- and material-dependent effects on altermagnetic order and electronic structure, ranging from robust order under quasiparticle renormalization to reduced spin splitting and spin-dependent spectral weight transfer~\cite{7nvm-s225, 261t-cs82, wkx4-mr24, q75s-35k6, dinunzio2026} .
Strong magnetic fluctuations can also produce band splittings in the electronic spectral function in the paramagnetic phase~\cite{73r4-gxsl}.
Together, these results establish how interactions can generate altermagnetism and reshape its spectral signatures, but leave its stability against competing order much less understood.

This stability question is constrained by a specific spin-group symmetry that relates opposite-spin sublattices through a crystal rotation combined with a spin flip, rather than through translation or inversion. 
The Coulomb interaction preserves this symmetry, so correlations cannot lift it explicitly. 
Any competing phase that breaks it must therefore emerge spontaneously, with an order parameter that transforms nontrivially under the combined spin–lattice operation.
Using the functional renormalization group, Ref.~\cite{llrq-1k9k} identified two secondary SDW instabilities that break altermagnetic symmetry in a weak-coupling metal with preexisting altermagnetic order.
It therefore leaves open whether dynamical correlations can destabilize altermagnetism when its interorbital compensation is generated self-consistently. 
Addressing this question requires capturing the feedback of nonlocal fluctuations on competing orbital and magnetic degrees of freedom, beyond band theory and local self-energy approaches.

We address this problem using the minimal two-orbital Hubbard model proposed in Ref.~\cite{PhysRevB.111.L020401}, which hosts an interaction-driven altermagnetic state with opposite spin polarizations in the two orbitals. 
The model is physically motivated by the $d_{xz}$ and $d_{yz}$ orbital structure of iron-based superconductors~\cite{PhysRevB.77.220503}.
Its noninteracting band structure features van Hove singularities (vHS) that promote itinerant magnetism and favor the formation of altermagnetic order.
We employ an advanced many-body method that enables a self-consistent treatment of nonperturbative local correlations and nonlocal collective fluctuations.
We find that the combination of FS nesting and vHS enhances spatial spin fluctuations, driving orbital-selective incommensurate SDW instabilities with mutually orthogonal ordering vectors for the two orbitals.
At intermediate temperatures, these fluctuations strongly reconstruct the electronic spectrum while preserving altermagnetic symmetry. 
Upon cooling toward the SDW-ordered state, accounting for the nonlocal correlations reverses the sign of the local interorbital spin susceptibility, from weakly antiferromagnetic to strongly ferromagnetic. 
The emerging SDW order therefore tends to align the local moments in the two orbitals, lifting the interorbital compensation required for altermagnetism. 
This ferromagnetic alignment occurs even without the conventional Hund's exchange mechanism~\cite{annurev-conmatphys-020911-125045, georges2024hund}.
Our results reveal that nonlocal dynamical correlations can destabilize altermagnetic order through a previously unexplored mechanism that noninteracting band theory and purely local approaches cannot capture.

\begin{figure}[t!]
\centering
\includegraphics[width=0.9\linewidth]{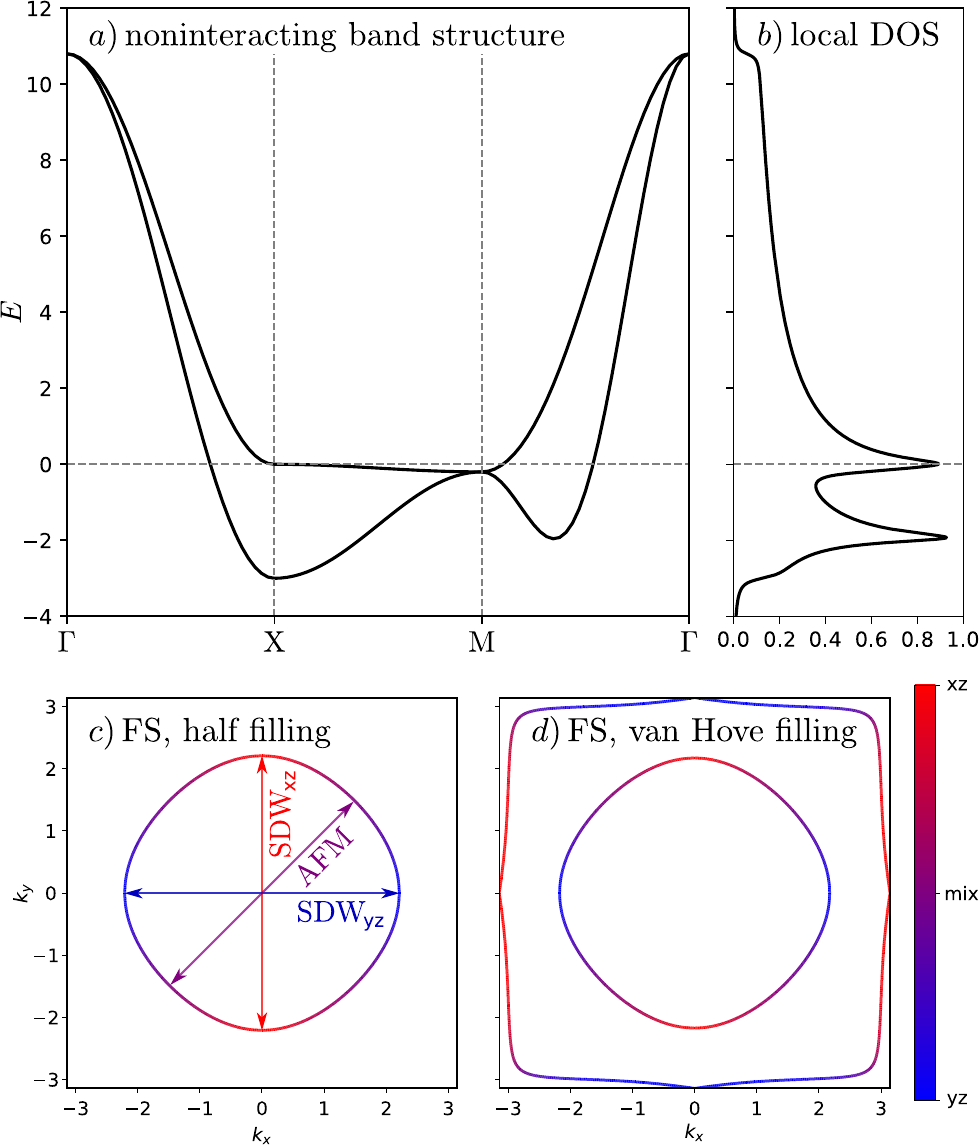}
\caption{
Top row: Noninteracting band struncture along the high-symmetry path in the BZ (a) and the local DOS (b). The zero energy corresponds to the van Hove filling. 
Bottom row: FS of the noninteracting model obtained at half filling (c) and at the van Hove filling (d). The colors indicate the orbital $d_{xz}$ (blue) and $d_{yz}$ (red) weights. The arrows indicate the nesting wave vectors corresponding to the AFM and orbital-dependent SDW fluctuations.
\label{fig:DFT}}
\end{figure}

{\it Model and symmetry.} 
We investigate the two-orbital Hubbard model introduced in Ref.~\cite{PhysRevB.111.L020401}, consisting of two symmetry-related orbitals ${1\equiv d_{xz}}$ and ${2\equiv d_{yz}}$ on each site of a square lattice.
The Hamiltonian is
\begin{align*}
H = &\sum_{{\bf k},l,l',\sigma} \varepsilon^{ll'}_{\bf k} c^{\dagger}_{{\bf k},l,\sigma} c^{\phantom{\dagger}}_{{\bf k},l',\sigma} + U\sum_{i,l} n_{i,l,\uparrow}n_{i,l,\downarrow},
\label{eq:Hlatt}
\end{align*}
where operators $c^{(\dagger)}_{i,l,\sigma}$ annihilate (create) an electron on the site $i$, at the orbital ${l^{(\prime)}\in\{1,2\}}$, with the spin projection ${\sigma\in\{\uparrow,\downarrow\}}$.
$n^{\phantom{\dagger}}_{i,l\sigma}=c^{\dagger}_{i,l,\sigma}c^{\phantom{\dagger}}_{i,l,\sigma}$ is the  density operator.
In this model, the two orbital dispersions are related by fourfold rotational symmetry and are hybridized via the interorbital hopping:
\begin{align*}
\varepsilon^{11}_{{\bf k}} &= -2 t_1 \cos k_x - 2 t_2 \cos k_y - 4 t_3 \cos k_x \cos k_y,\\
\varepsilon^{22}_{{\bf k}} &= -2 t_2 \cos k_x - 2 t_1 \cos k_y - 4 t_3 \cos k_x \cos k_y,\\
\varepsilon^{12}_{{\bf k}} &= -4 t_4 \sin k_x \sin k_y.
\end{align*}
Taking ${t=1}$ as the energy unit, we set ${t_1=-1}$, ${t_2=-1.75}$, ${t_3=-0.85}$, and ${t_4=-0.65}$, following Refs.~\cite{PhysRevLett.132.236701, PhysRevB.111.L020401}.
As illustrated in the upper panels of Fig.~\ref{fig:DFT}, this parameter set yields two vHSs in the noninteracting density of states (DOS), the first of which is encountered upon hole doping when the Fermi level crosses the upper band at the ${\text{X}=(0,\pi)}$ point.
Together with the orbital-dependent hopping structure that reflects the $d_{xz}$ and $d_{yz}$ character, these singularities were identified as key ingredients in the formation of the interaction-driven altermagnetic state~\cite{PhysRevB.111.L020401}. 
This state is characterized by antiparallel alignment of the local magnetic moments in the two orbitals, which results in zero net magnetization.

The interaction is local and includes only the intraorbital Hubbard repulsion $U$, with no explicit inter-orbital density-density or exchange (Hund's) coupling. 
Hund's coupling favors a high-spin state, reducing the tendency toward antiparallel alignment of the moments in different orbitals and thereby suppressing altermagnetism. 
Nevertheless, as we demonstrate below, nonlocal correlations dynamically generate an effective inter-orbital magnetic exchange even in the absence of bare inter-orbital interactions.  
In the following, we focus on ${U=20}$ and consider doping levels up to the first van Hove filling, at which altermagnetism is most stable~\cite{PhysRevB.111.L020401}.

The altermagnetic state is invariant under the symmetry operation $\mathcal{A}=C_{4z}\mathcal{T}$, where $\mathcal{T}$ denotes time reversal, which flips the spin pojection, and $C_{4z}$ is a $90^\circ$ lattice rotation that exchanges the $d_{xz}$ and $d_{yz}$ orbitals~\cite{PhysRevLett.132.236701, PhysRevB.111.L020401}.
The intraorbital Hubbard interaction is invariant under $\mathcal{A}$ because it permutes sites and orbitals and interchanges the spin labels locally.
Because the Hamiltonian is invariant under $\mathcal{A}$, electronic correlations cannot break this symmetry explicitly.
A competing phase that destroys the altermagnetic symmetry must therefore emerge through spontaneous symmetry breaking.
Describing the emergence of such a phase is challenging because its order parameter must transform nontrivially under $\mathcal A$, which couples a spatial rotation to spin reversal. 
A suitable treatment must therefore capture nonlocal correlations and their self-consistent feedback on both the electronic spectrum and the orbital-resolved magnetic response.

{\it Method.}
To address this challenge, we employ the advanced many-body dual triply irreducible local expansion (\mbox{D-TRILEX}) approach~\cite{PhysRevB.100.205115, PhysRevB.103.245123, 10.21468/SciPostPhys.13.2.036}, which consistently combines local electronic correlations with nonlocal collective fluctuations to capture competing instabilities in the system.  
Within \mbox{D-TRILEX}, local correlations are treated nonperturbatively through a DMFT impurity reference problem~\cite{RevModPhys.68.13}. 
This local treatment is especially relevant here, since the interaction-driven altermagnetic phase in this model was previously established using a computationally less demanding slave-boson (Gutzwiller) approximation, which treats local correlations in a manner related to DMFT~\cite{PhysRevB.111.L020401}. 
Nonlocal collective fluctuations are incorporated through a diagrammatic expansion around the DMFT impurity reference, retaining the leading particle-hole processes in the charge, spin, and orbital channels~\cite{StepanovHDR}. 
The \mbox{D-TRILEX} self-consistency loop couples the single-particle propagators to the collective fluctuations, capturing their mutual feedback~\cite{stepanov2021coexisting, vandelli2024adatoms, PhysRevB.110.L161106, PhysRevLett.132.236504, j6bj-gz7j, stepanov2026cuprates, 46h3-sprg}. 
The computationally efficient diagrammatic structure of the method enables applications to realistic multiorbital systems~\cite{PhysRevLett.127.207205, PhysRevLett.129.096404, PhysRevResearch.5.L022016, PhysRevLett.132.226501, stepanov2024charge, ts6y-zb6m, c9ch-w4vk, stepanov2026ruthenates}, cluster extensions~\cite{dhm8-5ss6, fossati2026}, and real-time dynamics~\cite{vglv-2rmv, gzwp-zd6t, bedirkhanov2026}.

\begin{figure}[t!]
\centering
\includegraphics[width=1\linewidth]{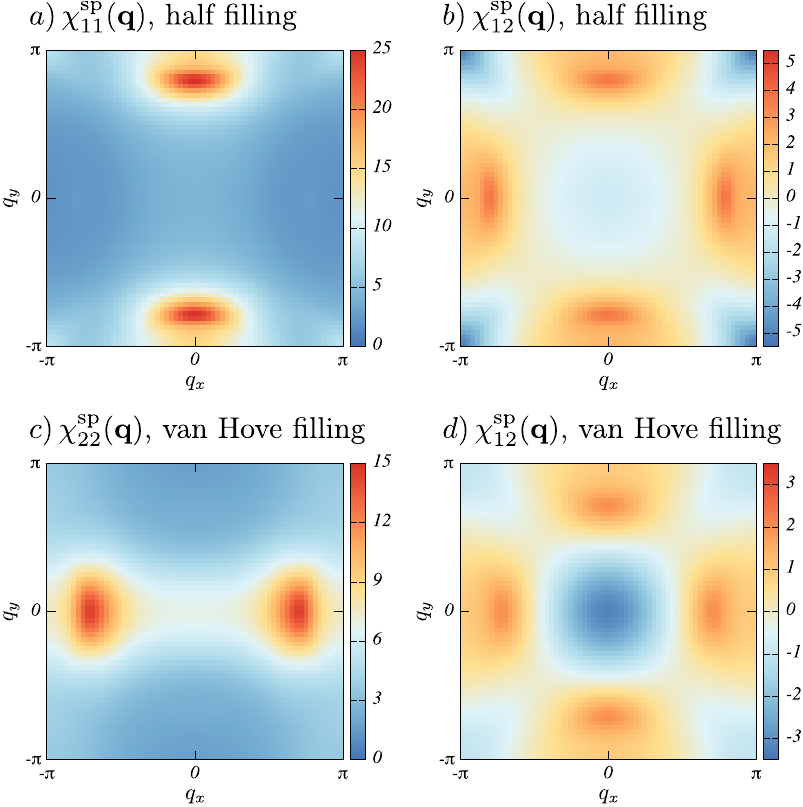}
\caption{Intraorbital (a,\,c) and interorbital (b,\,d) components of the static spin susceptibility $\chi^{\rm sp}_{ll'}({\bf q})$ calculated at half filling at ${T=0.111}$ (top panels) and at van Hove filling at ${T=0.100}$ (bottom panels).
\label{fig:Xsp_BZ}}
\end{figure}

{\it Results.}
At half filling, the FS shown in Fig.~\ref{fig:DFT}\,a) is nearly circular, with a slight distortion, and supports nesting. 
The colors indicate the orbital character: red denotes $d_{xz}$, blue denotes $d_{yz}$, and purple indicates mixed $d_{xz}/d_{yz}$ character. 
The orbital character of the nested FS sections determines the nesting-vector direction: the blue, $d_{yz}$-dominated sections are connected by vectors along $k_x$, whereas the red, $d_{xz}$-dominated sections are connected by vectors along $k_y$. 
This nesting gives rise to orbital-dependent incommensurate SDW fluctuations. 
Accordingly, the static intraorbital spin susceptibility for $d_{xz}$, $\chi^{\rm sp}_{11}({\bf q})$, shown in Fig.~\ref{fig:Xsp_BZ}\,a), has peaks along $q_y$. 
The corresponding $d_{yz}$ susceptibility, $\chi^{\rm sp}_{22}({\bf q})$, has a similar structure, with peaks along $q_x$, and is not shown.

The interorbital susceptibility $\chi^{\rm sp}_{12}({\bf q})$, shown in Fig.~\ref{fig:Xsp_BZ}\,b), exhibits two distinct responses: a stronger negative response at the antiferromagnetic (AFM) wave vector ${\mathrm{M}=(\pi,\pi)}$ and weaker positive responses at all four SDW wave vectors. 
We attribute the negative AFM response to direct nesting between FS regions of mixed orbital character, as shown in Fig.~\ref{fig:DFT}\,c). 
This nesting generates an effective kinetic superexchange, ${J\sim t^2/U}$, favoring AFM correlations between the magnetic moments in different orbitals. 
By contrast, the positive response at the SDW wave vectors does not arise from interorbital nesting. 
The Bethe–Salpeter equation (BSE), which determines the interacting spin susceptibility $\chi^{\rm sp}_{ll'}({\bf q})$ by coupling its orbital components, mixes the intra- and interorbital contributions. Consequently, the intraorbital SDW fluctuations also produce peaks in $\chi^{\rm sp}_{12}({\bf q})$. 
The leading eigenvalue of the BSE is maximal at the SDW wave vectors, identifying the incommensurate SDW as the leading magnetic instability. 
Consistently, the strongest intensity in the resulting $\chi^{\rm sp}_{ll'}({\bf q})$ occurs in the intraorbital components at these wave vectors.

\begin{figure}[t!]
\centering
\includegraphics[width=1\linewidth]{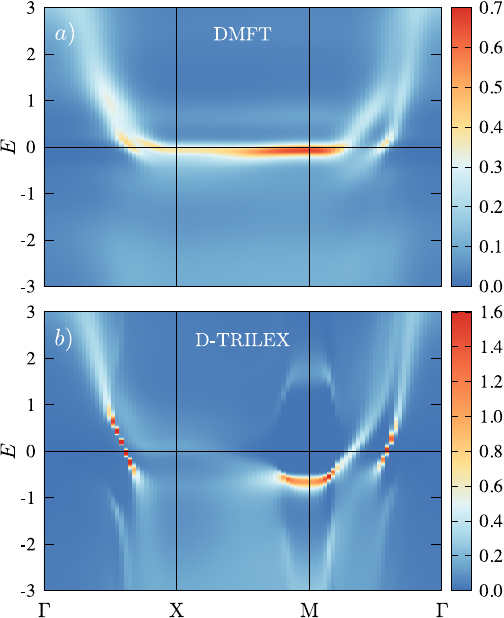}
\caption{Electronic spectral function calculated using DMFT (a) and \mbox{D-TRILEX} (b) at $T=0.1$ at the van Hove filling along the high-symmetry path through the BZ.
\label{fig:AkE}}
\end{figure}

At van Hove filling, the noninteracting FS, shown in Fig.~\ref{fig:DFT}\,d), develops an additional, roughly square sheet at the BZ edge, opening a new nesting channel. 
The original FS sheet remains, but its radius decreases slightly. 
The bottom panels of Fig.~\ref{fig:Xsp_BZ} show the orbital-resolved components of the static spin susceptibility at this filling. 
To illustrate the symmetry between the orbitals, panel (c) shows the intraorbital $d_{yz}$ component, $\chi^{\rm sp}_{22}({\bf q})$. 
It retains two incommensurate SDW peaks along $q_x$, shifted slightly toward smaller momenta. 
The interorbital susceptibility in panel (d) reveals four SDW peaks, as in the half-filled case. 
Its stronger response, however, shifts from the AFM wave vector to a broad feature near ${\Gamma=(0,0)}$. 
We attribute this negative response near $\Gamma$ to the same kinetic superexchange mechanism discussed above, now associated with nesting between FS regions of mixed orbital character on the additional sheet. 
The response near $\Gamma$ appears only as a subleading feature in the intraorbital susceptibility. 
The leading eigenvalue of the BSE for the spin susceptibility remains maximal at the incommensurate SDW wave vectors, identifying the SDW fluctuations as the leading magnetic instability even at hole doping.

At the considered temperature, ${T=0.1}$, spin fluctuations are already strong. 
At van Hove filling, the leading eigenvalue of the spin-channel BSE is ${\mathrm{LE}=0.75}$, indicating that the system is close to incommensurate SDW ordered state, which sets in when LE reaches unity.
In this regime, spin fluctuations substantially renormalize the electronic spectral function ${A({\bf k},E)}$, as seen in Fig.~\ref{fig:AkE}\,b). 
To illustrate the effect of nonlocal spin fluctuations, panel (a) presents the spectral function obtained within DMFT, which accounts only for local correlations. 
These correlations narrow the bandwidth of the noninteracting dispersion [Fig.~\ref{fig:DFT}\,a)] and redistribute the spectral weight, concentrating most of it in a flat band that lies at the Fermi energy at van Hove filling. 
This enhanced spectral weight at the Fermi level typically promotes collective electronic fluctuations~\cite{PhysRevB.64.165107, PhysRevB.67.125104, RevModPhys.84.299}. 
Accounting for nonlocal magnetic fluctuations within \mbox{D-TRILEX} substantially reshapes the spectrum [Fig.~\ref{fig:AkE}\,b)], making the flat band much less coherent than in DMFT [Fig.~\ref{fig:AkE}\,a)]. 
In addition, the flat band near ${\mathrm{M}=(\pi,\pi)}$ shifts down to ${E\simeq-0.65}$, while a satellite band appears at positive energy, ${E\simeq1.75}$. 
This satellite is reminiscent of a spin-polaron bound state, as discussed for other systems~\cite{katsnelson82, PhysRevB.91.155114, 46h3-sprg, c9ch-w4vk, 73r4-gxsl}. 
By contrast, the bands forming the circular FS sheet become highly coherent, strengthening the SDW fluctuations associated with this nesting.

\begin{figure}[t!]
\centering
\includegraphics[width=1\linewidth]{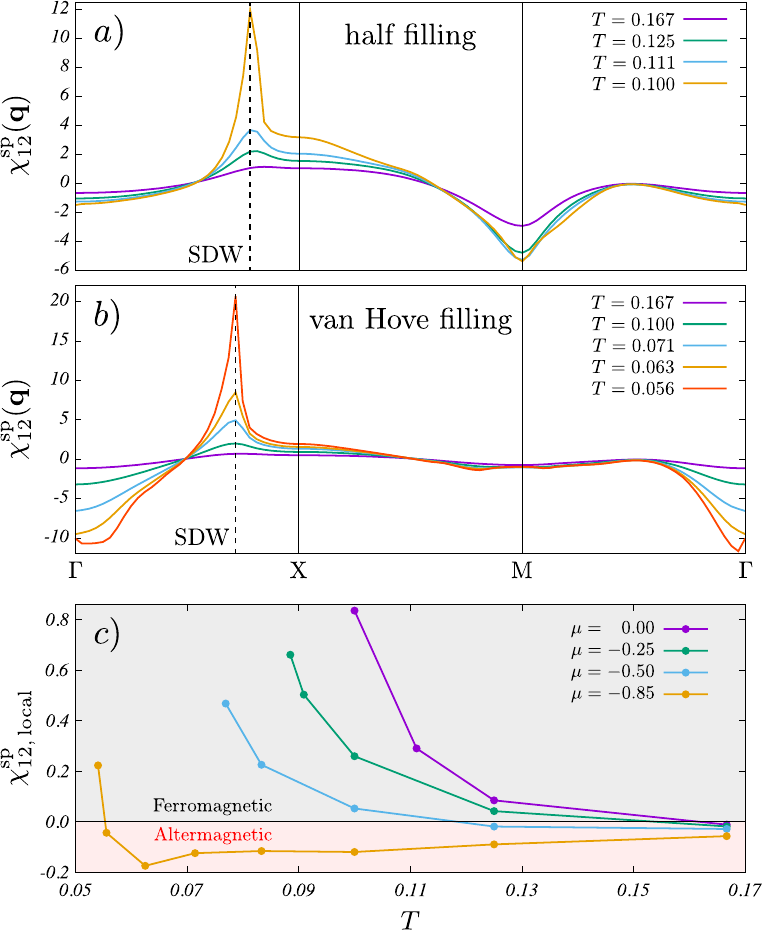}
\caption{The interorbital spin susceptibility $\chi^{\rm sp}_{12}({\bf q})$ calculated at half filling (a) and van Hove filling (b) along the high-symmetry path through the BZ for different temperatures. Panel (c) shows the evolution of the local interorbital susceptibility with temperature for different doping levels, from half filling (${\mu=0.00}$, magenta) to van Hove filling (${\mu=-0.85}$, orange). 
The shaded red and black regions in panel (c) highlight the altermagnetic and ferromagnetic regimes of local interorbital correlations. 
\label{fig:Xsp_evolution}}
\end{figure}

Interestingly, the orbital-selective SDW fluctuations preserve altermagnetic symmetry. 
The symmetry operation ${\mathcal A}$ maps the $q_x$ peaks of the $d_{yz}$ susceptibility onto the $q_y$ peaks of the $d_{xz}$ susceptibility, while its spin-reversal component $\mathcal{T}$ leaves the paramagnetic spin susceptibility unchanged.
Thus, whether the low-temperature SDW-ordered state is compatible with altermagnetism depends on the relative alignment of the local magnetic moments in the two orbitals.

To examine this alignment, we track the temperature and doping dependence of the interorbital spin susceptibility.
At half filling, it has a positive response at the incommensurate SDW wave vectors and a negative response at the AFM wave vector M. 
As shown in Fig.~\ref{fig:Xsp_evolution}\,a), cooling enhances both responses.
Nevertheless, the BSE eigenvalue analysis identifies the incommensurate SDW as the leading magnetic instability. 
Upon approaching the SDW transition at ${T=0.1}$ ($\mathrm{LE}=0.94$, orange curve), the positive response at the SDW wave vectors grows sharply toward divergence, whereas the negative AFM response remains substantial but finite. 
The growing SDW contribution outweighs the AFM contribution, and the local interorbital susceptibility becomes positive, as shown by the magenta curve (${\mu=0.00}$, half filling) in Fig.~\ref{fig:Xsp_evolution}\,c).

At van Hove filling [Fig.~\ref{fig:Xsp_evolution}\,b)], the interorbital susceptibility exhibits competing positive responses at the SDW wave vectors and a negative response near $\Gamma$. 
The latter appears much stronger than the AFM response at half filling and dominates over the SDW response in $\chi^{\rm sp}_{12}({\bf q})$. 
Accordingly, the local interorbital susceptibility, shown by the orange curve (${\mu=-0.85}$, van Hove filling) in Fig.~\ref{fig:Xsp_evolution}\,c), remains negative over a broad temperature range. 
This behavior helps explain the enhanced stability of altermagnetism near van Hove filling reported in Ref.~\cite{PhysRevB.111.L020401}. 
The additional FS sheet further promotes this stability by opening an interorbital nesting channel that favors antiparallel correlations between the local magnetic moments in the two orbitals. 
Nevertheless, the BSE continues to identify the SDW as the leading magnetic instability. 
Only very close to the SDW transition, at the lowest temperature for which we could converge the paramagnetic \mbox{D-TRILEX} calculation, $T=0.054$ ($\mathrm{LE}=0.98$), does the positive SDW response overtake the negative $\Gamma$ response and reverse the sign of the local interorbital susceptibility.

Figure~\ref{fig:Xsp_evolution},c) shows that, at intermediate temperatures, increasing hole doping toward van Hove filling strengthens the antiparallel correlations between the local moments in the two orbitals and lowers the transition temperature to the SDW-ordered state. 
Nevertheless, at every doping considered, the local interorbital susceptibility becomes positive as the SDW transition is approached. 
This positive response signals a tendency toward parallel alignment of the local magnetic moments in the two orbitals, which would lift the compensation required for altermagnetism in the SDW-ordered state. 
Remarkably, this tendency emerges without the conventional Hund's exchange that favors a local high-spin state~\cite{annurev-conmatphys-020911-125045, georges2024hund}. 
In our case, intraorbital FS nesting drives incommensurate SDW fluctuations, which induce a positive response at the SDW wave vectors in $\chi^{\rm sp}_{12}({\bf q})$ through the coupling between intra- and interorbital components of the spin susceptibility. 
Hund's coupling, if present, would only reinforce this tendency.

{\it Conclusions}.
We show that nonlocal correlations destabilize the interaction-driven altermagnetic state in the two-orbital Hubbard model, despite the Hamiltonian respects the corresponding symmetry. 
FS nesting generates orbital-selective incommensurate SDW fluctuations with mutually orthogonal ordering vectors. 
In the paramagnetic phase, these fluctuations strongly reconstruct the electronic spectral function while preserving altermagnetic symmetry.
Near the SDW transition, the positive SDW response in $\chi^{\rm sp}_{12}({\bf q})$ overcomes the competing negative response, reversing the local interorbital susceptibility from weakly antiferromagnetic to strongly ferromagnetic. 
Near van Hove filling, nesting on the additional FS sheet strengthens the negative response in $\chi^{\rm sp}_{12}({\bf q})$ and delays this reversal, consistent with the enhanced altermagnetic stability reported in Ref.~\cite{PhysRevB.111.L020401}. 
Nevertheless, the SDW remains the leading instability and ultimately lifts the interorbital compensation underlying altermagnetism.
Thus, symmetry-preserving interactions do not guarantee stable altermagnetic order: nonlocal dynamical correlations provide a previously unexplored route to competing SDW order, in which the local magnetic moments in the two orbitals align parallel even without Hund's exchange.

\begin{acknowledgments}
The author thanks Carlos Mejuto-Zaera and Massimo Capone for inspiring discussions.
The author acknowledges EuroHPC Joint Undertaking for awarding access to MareNostrum5 at Barcelona Supercomputing Center (BSC), Spain.
\end{acknowledgments}

\bibliography{Ref}

\end{document}